\documentclass[%
 superscriptaddress,
 amsmath,amssymb,
prx,
twocolumn
]{revtex4-2}

\usepackage{graphicx}
\usepackage{dcolumn}
\usepackage{bm}

\usepackage{microtype}

\usepackage{multirow}
\usepackage{booktabs} 
\usepackage{comment}
\usepackage{dsfont}
\usepackage{algpseudocode}
\usepackage{amsthm}

\usepackage{siunitx}

\usepackage{relsize}
\usepackage[dvipsnames]{xcolor}
\definecolor{myblue}{RGB}{35, 123, 148}
\definecolor{myred}{RGB}{242, 145, 0}
\usepackage{hyperref}
\hypersetup{
	colorlinks=true,
	linkcolor=myred,
	filecolor=myblue,      
	urlcolor=myblue,citecolor=myblue,
    pdftitle    = {Interpretable machine learning of quantum dynamics reveals slow scars in driven Rydberg arrays},
  pdfauthor   = {Paulin de Schoulepnikoff, Hendrik Poulsen Nautrup, Maksym Serbyn, Hans J. Briegel, Gorka Mu\~noz-Gil},
  pdfkeywords = {variational autoencoder, quantum many-body scars, Floquet, Rydberg atoms},
}
\usepackage{braket}

\definecolor{Teal}{RGB}{0,128,128}
\usepackage{amsmath}
\usepackage{amssymb}
\usepackage{mathtools}
\usepackage{amsthm}

\usepackage[capitalize]{cleveref}

\begin{document}

\title{Interpretable machine learning of quantum dynamics reveals \\ slow scars in driven Rydberg arrays}

\author{Paulin de Schoulepnikoff}
\email{paulin.de-schoulepnikoff@uibk.ac.at}
\affiliation{University of Innsbruck, Department for Theoretical Physics, Technikerstr. 21a, A-6020 Innsbruck, Austria}

\author{Hendrik Poulsen Nautrup} 
\affiliation{University of Innsbruck, Department for Theoretical Physics, Technikerstr. 21a, A-6020 Innsbruck, Austria}

\author{Maksym Serbyn} 
\affiliation{Institute of Science and Technology Austria (ISTA), Am Campus 1, 3400 Klosterneuburg, Austria}

\author{Hans J. Briegel} 
\affiliation{University of Innsbruck, Department for Theoretical Physics, Technikerstr. 21a, A-6020 Innsbruck, Austria}

\author{Gorka Mu\~noz-Gil} 
\affiliation{University of Innsbruck, Department for Theoretical Physics, Technikerstr. 21a, A-6020 Innsbruck, Austria}

\date{\today}

\begin{abstract}

Time-resolved projective measurements on quantum simulators can now access many-body dynamics in regimes that challenge classical methods. Yet extracting physical insight from such raw, stochastic data remains difficult. The main challenge is to find suitable observables that may help us characterize the wide variety of dynamical regimes these systems reach. Here we show that an interpretable generative model can identify such observables autonomously, and in doing so reveal dynamical phenomena that standard diagnostics miss. We introduce a variational autoencoder that compresses an entire time series of measurements into a few latent variables, while an autoregressive decoder generates samples at a user-specified time, even beyond the training window. We use this model to investigate a periodically driven chain of Rydberg atoms, where the model resolves the known frozen, thermalizing and scarred regimes without supervision. Most notably, it also discovers a regime that was undetected by commonly used time-averaged observables. This regime exhibits slow, high-quality scars without further Hamiltonian engineering, potentially enabling their realization in Rydberg quantum simulators. Our results highlight time-resolved representation learning as an efficient and powerful tool for discovering and characterizing dynamical phenomena directly from raw measurement data.

\end{abstract}

\maketitle

\section{Introduction} \label{sec:intro} 

Recent advances in quantum hardware have made it possible to study the dynamics of quantum many-body systems with unprecedented precision and control~\cite{bernien2017probing,andersen2025thermalization,king2025beyond,haghshenas2026digital}, probing a wide range of non-equilibrium phenomena, such as quantum many-body scars~\cite{bluvstein2021controlling,zhang2023many}, quantum coarsening~\cite{manovitz2025quantum} or far-from-equilibrium scaling~\cite{bensch2026observation}. Non-equilibrium dynamics is often hard to simulate classically~\cite{bandyopadhyay2026provable}, which is precisely what makes quantum simulators valuable. However, identifying and distinguishing regimes with interesting physics remains very challenging. To address this, observables have been devised, such as return fidelities~\cite{turner2018weak,hudomal2022driving} or time-averaged order parameters~\cite{bluvstein2021controlling,dutta2025prethermalization}, each tailored to reveal specific dynamical signatures. But what if certain dynamics remain undetectable through the lens of these predefined observables, or indistinguishable from other regimes? How can we be sure that we are exhaustively identifying all the dynamical regimes that a given quantum system can host?

Here we propose to close this gap with unsupervised machine learning. Our method, based on the variational autoencoder (VAE) architecture~\cite{kingma2013auto}, takes as input time series of measurements from the quantum system, i.e., collections of snapshots taken at different times, and compresses them into an interpretable latent space. This latent space encodes the observables necessary to characterize the dynamics across the parameter space of the quantum system. We build on recent advances in machine learning (ML) that have greatly benefited the analysis of quantum data, from the classification of phases of matter~\cite{carrasquilla2017machine,van2017learning,bohrdt2019classifying,rem2019identifying} to the extraction of physical descriptors directly from raw measurements~\cite{miles2021correlator,suresh2025interpretable,iten2020discovering,moller2026learning}. In particular, ML has proven valuable for investigating quantum dynamics, for example to identify specific states and phases~\cite{van2018learning,szoldra2022unsupervised} or to learn their evolution~\cite{kaneko2025forecasting,li2026learning,choi2022learning}. However, these approaches typically operate in a different scenario, in which the relevant observables are known in advance or a learning target is predefined. We consider here a different objective: to remove prior bias and identify, in a purely agnostic way, the dynamical regimes present in the data.

\begin{figure*}[t]
    \centering
    \includegraphics[width=0.85\linewidth]{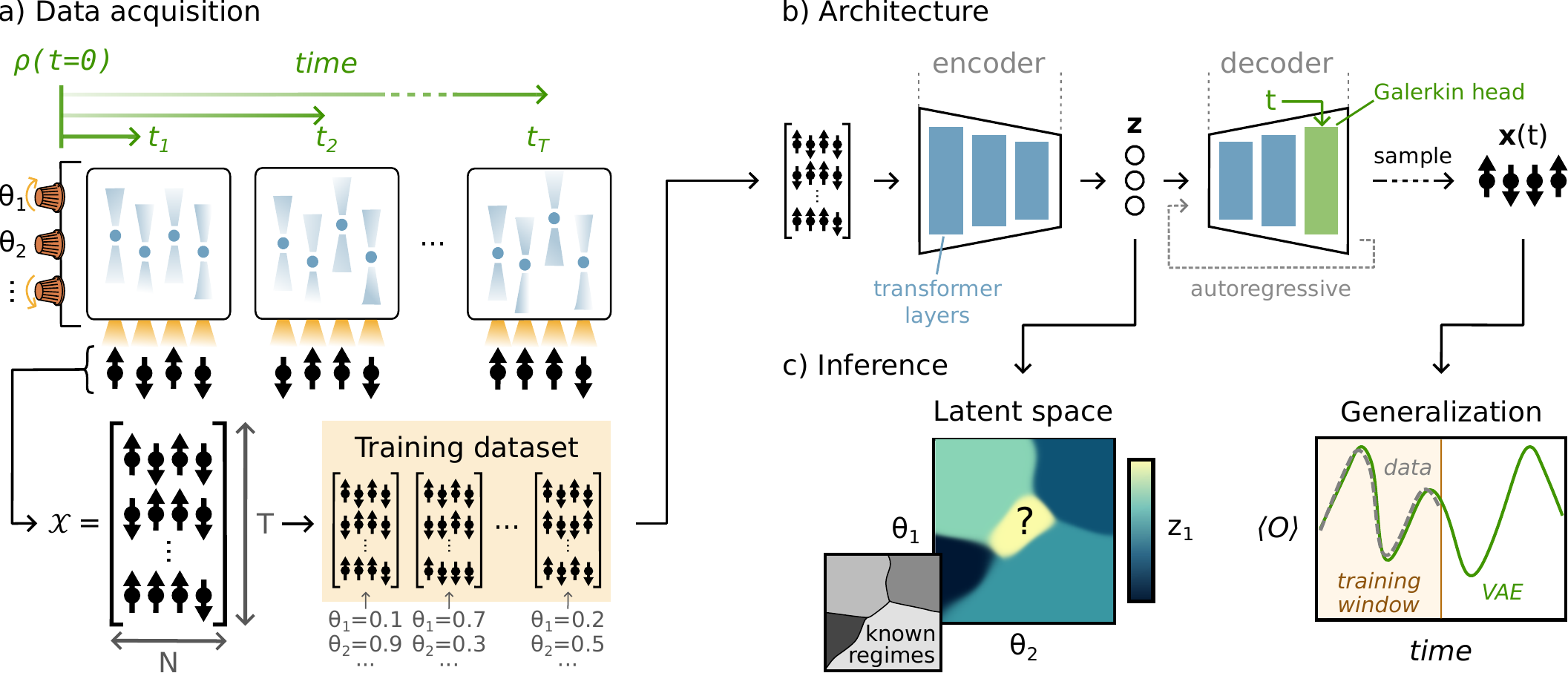}
    \caption{\textbf{Illustration of the proposed pipeline.} \textbf{a)} For different experimental parameters $\boldsymbol\theta$, a quantum system of $N$ sites is prepared, evolved up to time $t_k$, and measured, giving a configuration with each site being either up or down (meaning either a $+1$ or $-1$ eigenvalue of the measured observable). Repeating for $T$ different final times, this produces a measurement time series of shape $T\times N$ used as input to the VAE in \textbf{b)}. The VAE is composed of two neural networks built with transformer layers. The encoder maps its input to a few latent variables $\mathbf z$. The decoder takes $\mathbf z$ and $t$ as input and outputs the measurement distribution at that time in an autoregressive fashion using a Galerkin head.  \textbf{c)} Inspecting the values of the learned latent neurons across the parameter space provides insight into the system’s dynamical phase diagram and can reveal unexpected regimes (left). We can sample configurations from the decoder at any time, even beyond the training window, and observe how the expectation value of an observable evolves (right).}
    \label{fig:data_aquisition_and_VAE_archi}
\end{figure*}

We first showcase the strength of our new method on a benchmark example, a spin chain evolving under the transverse-field Ising model (TFIM) after a global quench~\cite{schmitt2020quantum}, where the model identifies the known observable that distinguishes the existing dynamical regimes: the time-averaged magnetization. We then turn to a more complex system, a chain of neutral atoms in the Rydberg-blockade regime evolving under the cosine-driven approximate PXP Hamiltonian~\cite{bluvstein2021controlling,hudomal2022driving}. The dynamics of this model has been studied extensively owing to the appearance of quantum many-body scars: persistent revivals of special initial states that evade the thermalization expected from the eigenstate thermalization hypothesis~\cite{turner2018weak}. Despite the large body of work on this model~\cite{moudgalya2022quantum}, our method singles out isolated drive parameters where the Néel state shows anomalously slow dynamics that previous works relying on commonly used observables have missed~\cite{hudomal2022driving,dutta2025prethermalization}. 
At these specific points, the system has an effective description that mimics recent proposals for enhanced scarring~\cite{choi2019emergent,khemani2019signatures,bull2020quantum}, which suggests the possibility of realizing such long-sought regimes in near-term experimental setups.
More importantly, this finding demonstrates the power of the proposed method to discover new dynamical phenomena agnostically and purely from raw measurement data.

\section{Methods}

\subsection{Data}

We consider a quantum system of $N$ particles prepared in a fixed initial state, with density matrix $\rho(0)$, undergoing unitary evolution $\rho(t)=U_{\boldsymbol\theta}(t)\rho(0)U_{\boldsymbol\theta}^\dagger(t)$, where ${\boldsymbol\theta}$ are controllable parameters such as interaction strengths or global fields (see~\cref{fig:data_aquisition_and_VAE_archi}a). At time $t_k$, each particle is measured in a fixed local basis, resulting in a snapshot $\mathbf{x}(t_k)=[x_1(t_k),\dots,x_N(t_k)]$, where $x_i$ is the measurement outcome of the $i$-th particle. Collecting snapshots at different times yields a time series $\mathcal{X}=[\mathbf{x}(t_1),\dots,\mathbf{x}(t_T)]$. Collecting $M$ time series across the parameter space of ${\boldsymbol\theta}$ produces a dataset $\mathcal{D}=\{\mathcal{X}^{(m)}\}_{m=1}^{M}$. We stress that this training dataset contains no further information about $U_{\boldsymbol\theta}$ or ${\boldsymbol\theta}$: only the sampled time series of snapshots. We also note that in this work we restrict to a single measurement basis, but the same setup can easily be extended to other measurement scenarios~\cite{de2026discovering}. Furthermore, we consider fixed, regular measurement times, as well as fixed initial states, but both conditions can be relaxed (see Discussion).

\subsection{Learning representations of quantum dynamics}

The proposed model is based on the variational autoencoder (VAE) architecture~\cite{kingma2013auto} and consists of two neural networks (see~\cref{fig:data_aquisition_and_VAE_archi}b and \cref{an:NN_archi} for details). The encoder $q$, composed of multiple transformer layers, takes an entire time series $\mathcal{X}$ as input and outputs the mean $\mu_i$ and variance $\sigma_i^2$ of a Gaussian posterior over the latent variables $z_i$. 
To enable the prediction of time series, we propose that the decoder $p$ takes as input not only the usual vector $\mathbf{z}$, but also time $t\in\mathbb{R}$, and predicts the probability of each measurement outcome $x_i$ autoregressively,
\begin{equation}\label{eq:conditional_proba}
p(\mathbf x|\mathbf z,t)=\prod_{i=1}^{N}p(x_i|x_{<i},\mathbf{z},t),
\end{equation}
which is a factorization that captures many-body correlations beyond mean-field descriptors~\cite{de2025interpretable}. In practice, a set of transformer layers processes the previous spatial outcomes $x_{<i}$ conditioned on $\mathbf z$, and a final Galerkin head~\cite{sinibaldi2026time} accounts for the input time to predict the above probabilities. Importantly, since time enters as an input to the decoder, one can generate snapshots at any given time, even beyond training times (\cref{fig:data_aquisition_and_VAE_archi}c). 

Given the dataset $\mathcal{D}$, the VAE is trained by minimizing the loss
\begin{equation} 
\label{eq:loss}
\begin{split}
    \mathcal{L} = \frac{1}{M}\sum_{m=1}^{M}\Big(&-\mathbb{E}_q[\log p(\mathcal{X}^{(m)}|\mathbf{z})] \\
    &+ \beta \mathrm{KL}[q(\mathbf{z}|\mathcal{X}^{(m)})\,\|\,\tilde{p}(\mathbf{z})]\Big),
\end{split}
\end{equation}
with $\log p(\mathcal{X}^{(m)}|\mathbf{z})=\sum_{k=1}^T \log p(\mathbf x(t_k)|\mathbf z,t_k)$ introduced above.
The first term is the negative log-likelihood of the measured time series and the second is the Kullback--Leibler divergence between the posterior latent distribution and the uninformed prior $\tilde{p}(\mathbf z)=\mathcal N(0,\mathds{1})$. The competition between the two terms, balanced by the hyperparameter $\beta$~\cite{higgins2017beta}, forces the model to encode information in a minimal number of latent neurons, so-called active neurons, sufficient to faithfully generate the data, while the others collapse to the prior. 
This behavior makes VAEs particularly suited to finding interpretable representations of quantum dynamics: in order to generate a sample at a given time $t$, the decoder only has access to the latent space and the given time. Hence, all the time-independent observables necessary to characterize different dynamical behaviors must be encoded in the latent space (\cref{fig:data_aquisition_and_VAE_archi}c). Moreover, the number of active neurons gives information on the minimal set of observables needed to characterize the dynamics. As we show below, and has already been shown in Ref.~\cite{de2026discovering} in the static regime, these can go beyond known observables, allowing the discovery of phenomena that only specific observables reveal.

\section{Results}

In this section we apply the proposed method to two datasets. First, we benchmark the approach with snapshots taken from a spin chain evolving under the transverse-field Ising Hamiltonian. Next, we use the method to investigate the evolution of a chain of neutral atoms under a driven Rydberg Hamiltonian. The latter analysis reveals a new regime related to many-body scars.

\subsection{Quench of the transverse-field Ising chain}\label{sec:TFIM}

We start by considering a ring of $N=12$ spins initially prepared in $|+\rangle^{\otimes N}$ and following a unitary evolution under $U(t)=e^{-iH_{\rm TFIM}t}$, where
\begin{equation}
H_{\rm TFIM}=-\sum_i\sigma^z_i\sigma^z_{i+1}-g\sum_i\sigma^x_i,
\end{equation}
is the transverse-field Ising model~\cite{pfeuty1970one}. 

We create a training set with snapshots taken in the $\sigma^x$ basis for $g\in\{1,1.25,1.5,1.75,2\}$ and at 76 times uniformly spaced in $t\in[0,15]$. For each fixed time and $g$, we generate 1000 configurations. This global quench is integrable and its relaxation is well understood in terms of quasiparticles~\cite{calabrese2011quantum}, which makes it a standard benchmark for ML approaches to quantum dynamics~\cite{schmitt2020quantum}.

\begin{figure}
    \centering
    \includegraphics[width=1.\linewidth]{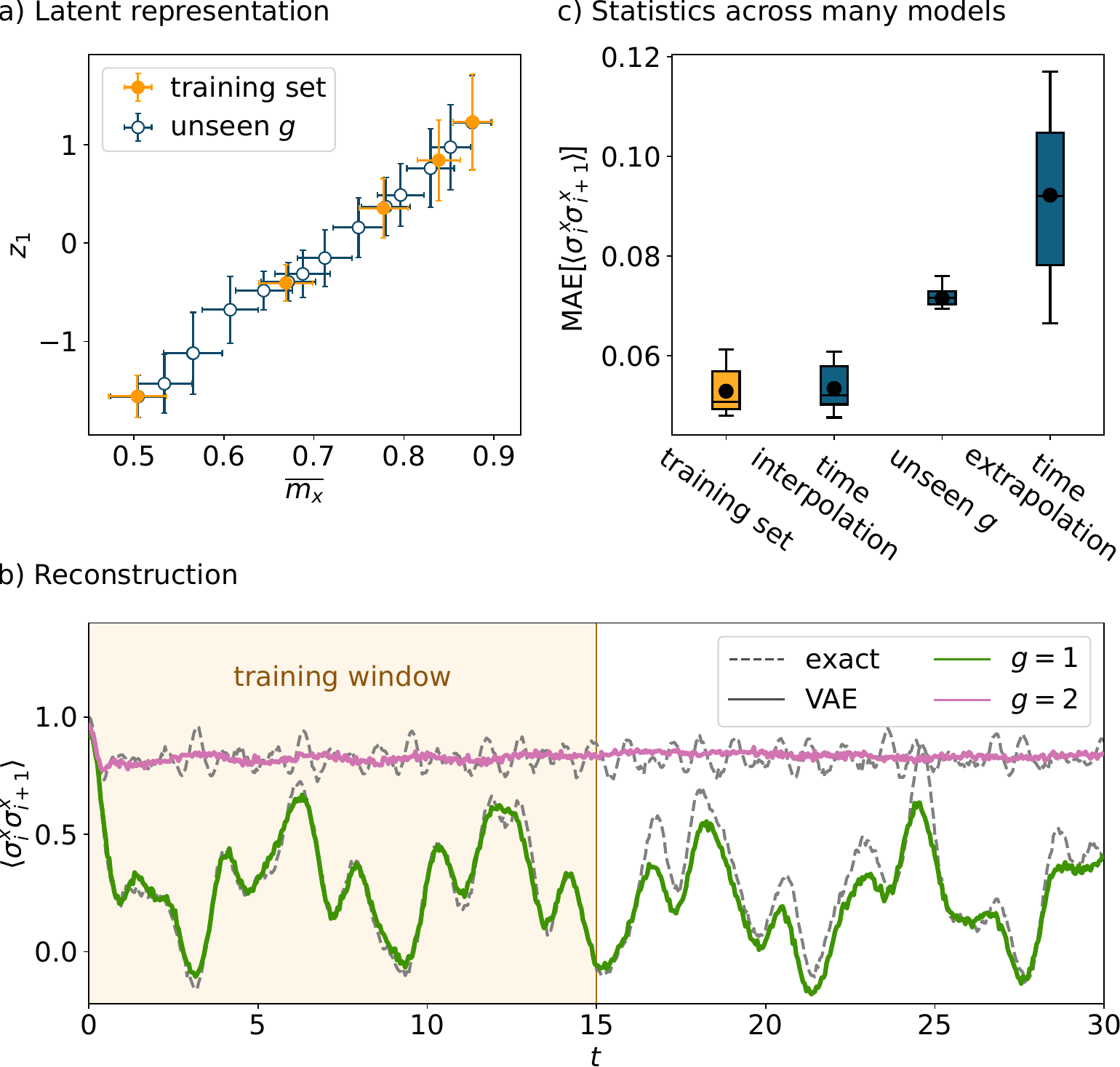}
    \caption{\textbf{Benchmark on a quench of the transverse-field Ising chain.} \textbf{a)} The single active latent variable $z_1$ depends linearly on the time-averaged magnetization $\overline{m_x}$. The error bars show the standard deviation across the batch. \textbf{b)} Decoder samples (solid) reconstruct the nearest-neighbor correlator $\langle\sigma^x_i\sigma^x_{i+1}\rangle(t)$ of the exact dynamics (dashed) for $g=1$ (green) and $g=2$ (pink). The shaded region marks the training window. \textbf{c)} The mean absolute error (MAE) on the nearest-neighbor correlator, averaged over 10 different training initializations, showcasing the generative power of the VAE over samples in the training set (orange) and for various types of generalization (blue).}
    \label{fig:TFIM}
\end{figure}

Training the VAE on this dataset results in a single active neuron, $z_1$, out of five available (see~\cref{an:TFIM}). Its value is linear in the time-averaged magnetization $\overline{m_x} = \frac{1}{NT}\sum_{k=1}^T\sum_{i=1}^N \langle \sigma_i^x(t_k)\rangle$ (see~\cref{fig:TFIM}a). This identifies $\overline{m_x}$ as the only necessary observable to characterize the parameter space of this system. We also present the predicted $z_1$ for trajectories drawn from unseen $g\in[1,2]$. These fall on the same line in~\cref{fig:TFIM}a, showing that the encoder interpolates well to unseen parameters within the training range.

\begin{figure*}[t]
    \centering
    \includegraphics[width=\linewidth]{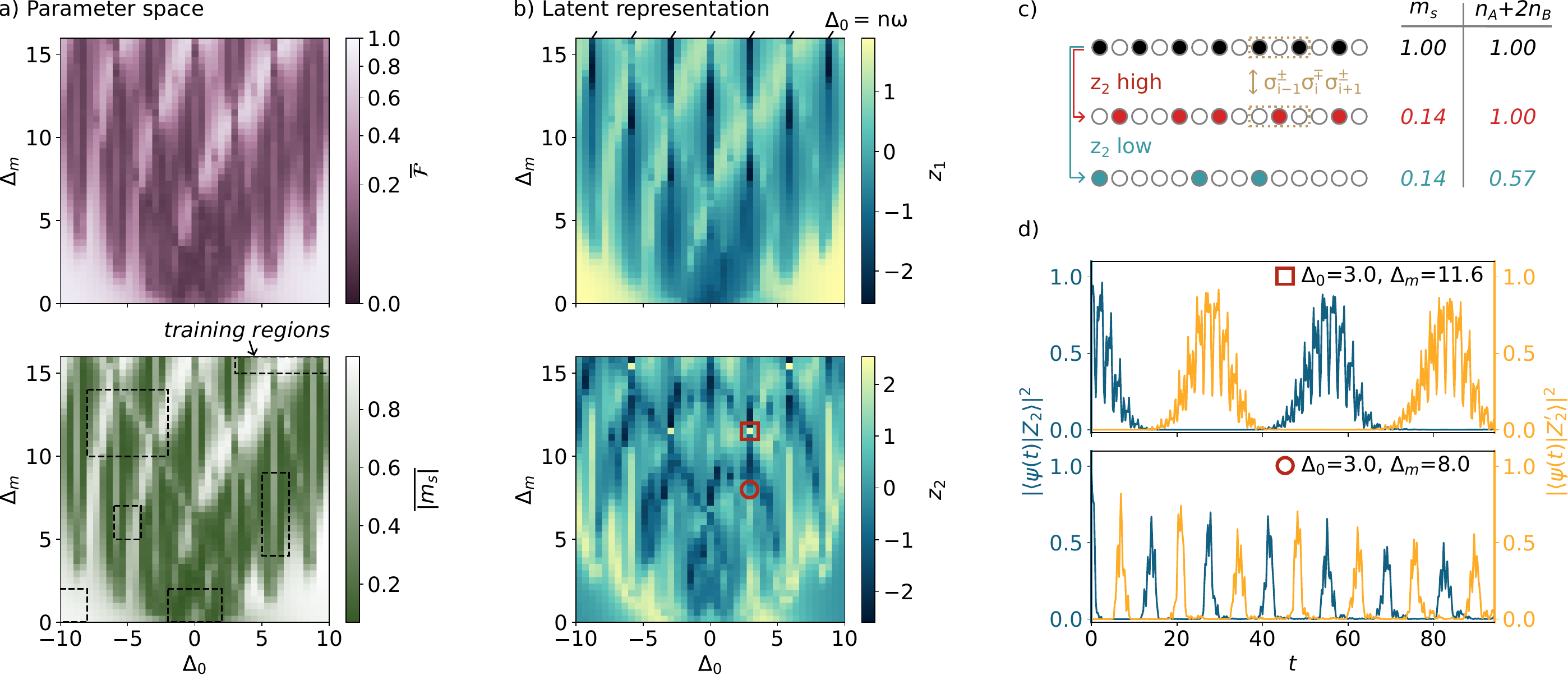}
    \caption{\textbf{Unsupervised representation of the driven PXP chain.} \textbf{a)} Time-averaged return probability $\overline{\mathcal{F}}$ (top, exact) and absolute staggered magnetization $\overline{|m_s|}$ (bottom, from data) across the drive parameters $\Delta_0$ and $\Delta_m$ with a fixed frequency $\omega=3$. Dashed rectangles mark the parameter ranges included in the training set. \textbf{b)} The two active latent variables $z_{1,2}$ across the parameter space, showcasing the regimes identified by the VAE, with $z_2$ clearly highlighting the Bessel zeros.
    Diagonal ticks above the $z_1$ panel mark the resonance lines $\Delta_0=n\omega$. 
    \textbf{c)} Example of two dynamical processes distinguished by $z_2\sim n_A+2n_B$ with the two sublattices $A$, $B$ for odd and even sites. \textbf{d)} Return probability of the Néel ($|Z_2\rangle$, blue) and anti-Néel ($|Z_2'\rangle$, orange) states reveals slow dynamics at the isolated point $(\Delta_0,\Delta_m)=(3,11.6)$ (top), compared with an ordinary scarred point $(\Delta_0,\Delta_m)=(3,8)$ (bottom). 
    }
    \label{fig:PXPdriven}
\end{figure*}

An important consideration when training VAEs is their reconstruction quality: poor reconstruction means that the information encoded in the latent space does not accurately describe the data, and hence one cannot trust the learned representation. In \cref{fig:TFIM}b we show the nearest-neighbor correlator $\langle\sigma^x_i\sigma^x_{i+1}\rangle(t)$ for samples generated by the VAE at the two extremes $g=1,2$.  The VAE accurately captures the dynamical behavior at the training times, between them, and up to $t=30$ (which is twice the training window). At $g=1$, the dynamics shows large-amplitude oscillations and the model successfully captures their frequencies. At $g=2$, where the oscillations are weak, it reproduces the mean behavior and neglects small fluctuations that contribute little to the reconstruction loss.

Finally, we test the robustness of the method to extrapolation and to model initialization. We therefore train ten models with different initializations and different random partitions of the dataset into batches. \Cref{fig:TFIM}c shows the mean absolute error (MAE) on the nearest-neighbor correlator, which varies little between seeds, demonstrating the robustness of the method. We stress that perfect reconstruction is not the goal of the method. The encoder only sees a finite number of snapshots per time series, and the KL term limits the information stored in $\mathbf z$. Decreasing $\beta$ in \cref{eq:loss} could improve the reconstruction, but at the cost of the interpretability of the latent representation, which is the primary goal of the method. Reconstruction is nonetheless a useful probe, as the representation can only distinguish dynamics that the decoder can regenerate. Further analysis is presented in~\cref{an:TFIM}.

\subsection{Unsupervised representation of a driven Rydberg chain}\label{sec:PXP}

We now consider the evolution of a chain of Rydberg atoms in the blockade regime, approximated by the PXP model~\cite{fendley2004competing,lesanovsky2012interacting,turner2018quantum}, with a periodically modulated detuning~\cite{bluvstein2021controlling},
\begin{equation}\label{eq:H_PXP_drive}
H(t)=H_{\text{PXP}} + \sum_i\big[\Delta_0+\Delta_m\cos(\omega t)\big]n_i,
\end{equation}
with 
\begin{equation}\label{eq:H_PXP}
H_{\text{PXP}}=\sum_iP_{i-1}\sigma_i^xP_{i+1}.
\end{equation}
Here $P_i=|0\rangle_i\langle0|_i$ and $n_i=|1\rangle_i\langle1|_i$ project onto the ground ($|0\rangle$) and Rydberg ($|1\rangle$) states and $\sigma_i^x=|0\rangle_i\langle1|_i+|1\rangle_i\langle0|_i$. This system exhibits rich dynamics as a function of the detuning parameters $\Delta_0$, $\Delta_m$. In particular, it hosts various scarred regimes~\cite{hudomal2022driving}, where the system, initially prepared in the Néel state $|Z_2\rangle=|1010\cdots\rangle$, periodically returns to it, avoiding thermalization and showing weak ergodicity breaking~\cite{turner2018weak}. 

Two commonly used observables for studying the dynamics of this system are the time-averaged return probability $\overline{\mathcal F}=\frac{1}{T}\sum_{k=1}^T|\langle Z_2|\psi(t_k)\rangle|^2$, and the time average of the absolute staggered magnetization $\overline{|m_s|}$, with $m_s=\frac1N\sum_{i=1}^N(-1)^{i+1}\langle\sigma^z_i\rangle$, where $\sigma_i^z=|1\rangle_i\langle1|_i-|0\rangle_i\langle0|_i$ (\cref{fig:PXPdriven}a).
Using these observables, one identifies different regimes: for large $|\Delta_0|$ and small $\Delta_m$ the large detuning renders the Rabi coupling off-resonant, so that the state remains frozen ($\overline{\mathcal F},\overline{|m_s|}\approx1$). In the rest of the parameter space, the state generically thermalizes and $\overline{\mathcal F},\overline{|m_s|}\approx0$. However, special regions exhibit both large $\overline{\mathcal F}$ and $\overline{|m_s|}$, which correspond to distinct scarred regimes~\cite{hudomal2022driving}.

We train the VAE on time series of $\sigma_i^z$ snapshots of a periodic chain with $N=14$, a fixed frequency $\omega=3$ and 101 times uniformly spaced over 20 drive periods $t\in[0,41.9]$. The training set contains snapshots sampled at a few chosen regions of the drive-parameter space (dashed rectangles in~\cref{fig:PXPdriven}a, bottom), which allows us to test the generalization power of the model (see~\cref{an:PXP_training}). We use 500 time series per drive parameter. During training, the VAE learns to encode information in two active neurons out of the five available ones. Their values across the parameter space are shown in~\cref{fig:PXPdriven}b. The first, $z_1$, closely matches the staggered magnetization, $\overline{|m_s|}$. It resolves the frozen, thermalizing, and scarred regimes mentioned above. Additionally, this neuron highlights stripes on the resonance lines $\Delta_0=n\omega$ ($n\in\mathbb Z$), where it reaches its lowest values. There, the effective detuning vanishes and, to leading order in $1/\omega$, the dynamics is generated by a rescaled PXP model, $(-1)^nJ_n(\Delta_m/\omega)H_{\rm PXP}$, with $J_n$ being the Bessel function of the first kind (see \cref{an:vanvleck})~\cite{bluvstein2021controlling, hudomal2022driving}. 

The physical content of the second latent neuron $z_2$ is less obvious. To identify it, we fit $z_2$ with a linear function of the measurement outcomes,
\begin{equation}
f(\mathcal{X})=\frac1T\sum_{k=1}^T\sum_{i=1}^{N}a_{i}\,x_i(t_k)+b,
\label{eq:fit}
\end{equation}
with $x_i=\pm1$. The optimized coefficients then provide direct insight into the observable that $z_2$ encodes. In particular, all $a_i$ have the same sign and alternate in magnitude between the sublattices $A$ (odd sites, occupied in $|Z_2\rangle$) and $B$ (even sites), with $a_B\approx2a_A$ (\cref{an:PXP_SR}). Hence $z_2$ encodes $\overline{n_A}+2\overline{n_B}$, with $n_{A,B}$ the occupation density per sublattice. Interestingly, $z_2$ distinguishes two ways of losing staggered order (\cref{fig:PXPdriven}c). Starting from the N\'eel state (black, $m_s=1$, $n_A+2n_B = 1$), high $z_2$ (red) corresponds to dynamics dominated by the exchange $|1_A0_B1_A\rangle\to|0_A1_B0_A\rangle$, which leaves the weighted occupation number $n_A+2n_B$ unchanged but lowers $m_s$ by creating domain walls between clusters of opposite N\'eel order. Conversely, low $z_2$ (teal) corresponds to dynamics in which the number of excitations is strongly reduced, so that $n_A+2n_B$ decreases while $m_s$ reaches the same value as in the high $z_2$ case, here because the chain is depleted rather than split into domains. This not only highlights the need for two distinct observables (and hence two latent neurons) to distinguish the dynamical regimes of this model but also makes these observables explicit and gives them a physical meaning.

Most importantly, $z_2$ clearly singles out four isolated points, at $(\Delta_0,\Delta_m)\simeq(\pm3,11.6)$ and $(\pm6,15.6)$, which are not visible in the common observables $\overline{\mathcal F}$ or $\overline{|m_s|}$. They lie on the resonance lines $n=\pm1,\pm2$, at the first zeros of the corresponding Bessel functions, $J_{|n|}(\Delta_m/\omega)=0$. The latent values indicate scar-like dynamics (low $z_1$) dominated by sublattice transfer (large $z_2$).
Inspecting the return probability to the Néel and anti-Néel states (\cref{fig:PXPdriven}d), these points showcase unexpectedly slow dynamics (upper panel) compared to ordinary scars (lower panel). Moreover, one can already observe here that the first return to the Néel state, which happens beyond the training window, reaches a higher fidelity than in typical scars. Such a regime was, to the best of our knowledge, not known to exist in the driven PXP Hamiltonian. In the next section, we further analyze these specific points, derive an effective Hamiltonian and assess the quality of the scars.

\subsection{Effective Hamiltonian of the discovered slow scars at Bessel zeros}

To further understand the properties of the drive parameters highlighted by $z_2$, we move to the frame rotating with the drive in \cref{eq:H_PXP_drive} and decompose the evolution as $U(t,0)=e^{-i\mathcal K(t)}e^{-iH_{\rm eff}t}e^{i\mathcal K(0)}$. The time-independent effective Hamiltonian $H_{\rm eff}$ generates the slow dynamics, while the periodic kick operator $\mathcal K(t)$ captures the micromotion. Both operators can be obtained as power series in the ratio of the PXP coupling to the drive frequency, here $1/\omega$, using the van Vleck expansion~\cite{eckardt2015high}. On the resonance lines $\Delta_0=n\omega$, the leading order of $H_{\rm eff}$ is PXP with a renormalized coupling, $(-1)^nJ_n(\Delta_m/\omega)H_{\rm PXP}$, which vanishes at the zeros of $J_n$, as in coherent destruction of tunneling~\cite{grossmann1991coherent,eckardt2017colloquium} and dynamical freezing~\cite{das2010exotic,sarkar2025harmonic}. Importantly, we find that the first-order term vanishes there as well, so that the dynamics is generated at second order (see~\cref{an:vanvleck}),
\begin{equation}\label{eq:HF_vanVleck}
H_{\rm eff}=\frac{g_2(\alpha)}{\omega^2}\,O_2+\mathcal O(\omega^{-3}),
\end{equation}
with
\begin{equation}\label{eq:O2}
\begin{split}
O_2={}&\sum_k P_{k-1}\sigma^x_kP_{k+1}\Big(1-\frac{n_{k-2}+n_{k+2}}{3}\Big)\\
&-\frac13\sum_i\big(\Pi_i+\Pi_i^\dagger\big),
\end{split}
\end{equation}
$\alpha=\Delta_m/\omega$ and $\Pi_i=P_{i-1}\sigma^+_i\sigma^-_{i+1}\sigma^+_{i+2}P_{i+3}$.

The operator $O_2$ is the same at every zero of every $J_n$, only the rate $g_2(\alpha)$ changes. $O_2$ is composed of two terms. The first term is the PXP model with a next-nearest-neighbor-dependent correction known to stabilize scars, but with larger prefactor~\cite{choi2019emergent,khemani2019signatures,bull2020quantum}. 
The second term describes the $|010\rangle\leftrightarrow|101\rangle$ process mentioned above. 
Terms of this form also arise at third order in strong-drive Floquet perturbation theory for square-pulse drives~\cite{mukherjee2020dynamics,roy2026dressed}, where they were recently used to study the Rydberg vacuum and zero-quasienergy states. Here they appear from a cosine drive at the zeros of $J_n$. To our knowledge, neither their effect on N\'eel-state scars nor the combination of these two terms has been analyzed. See~\cref{an:O2_local_form} for a further study on this.

\begin{figure}
    \centering
    \includegraphics[width=0.9\linewidth]{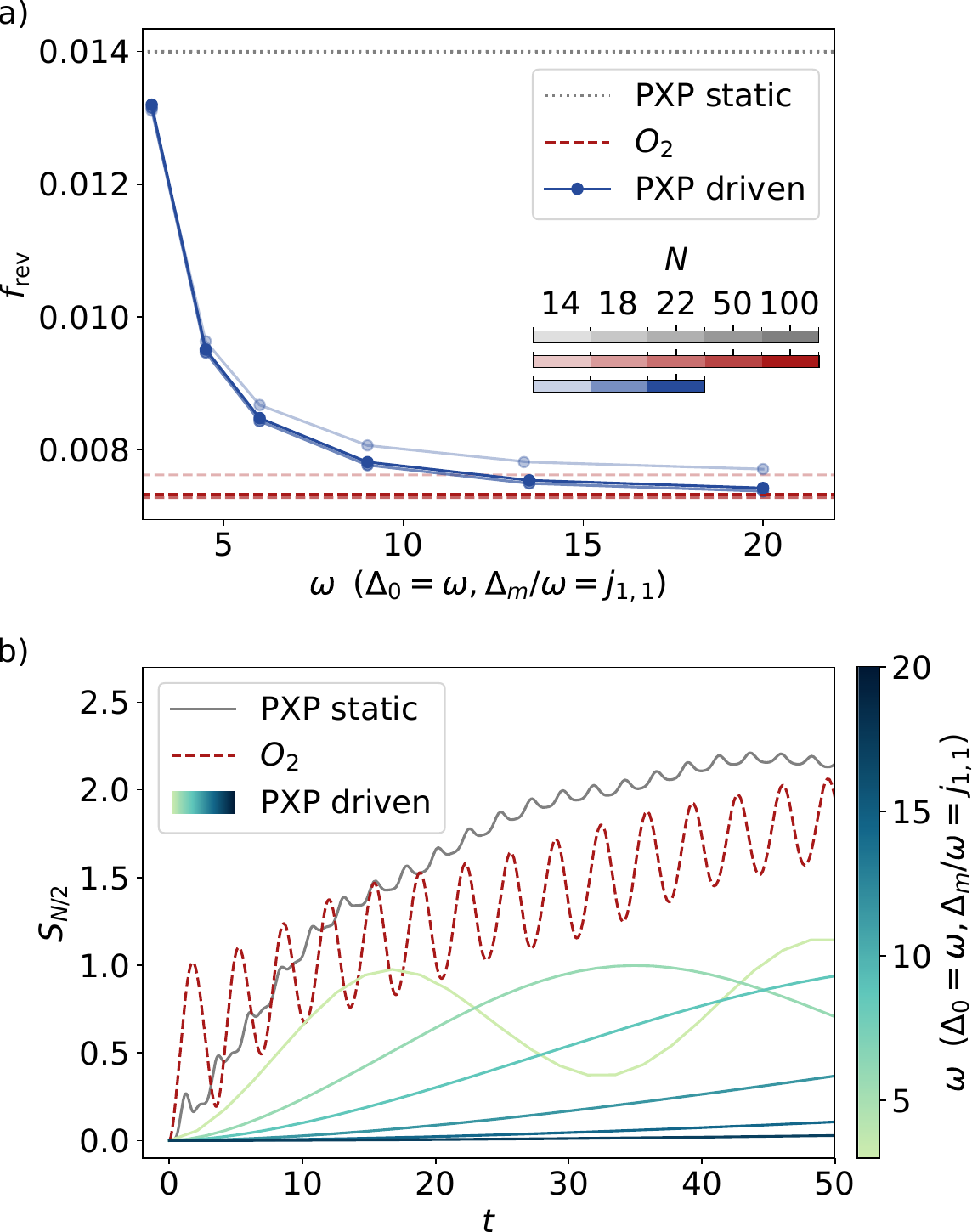}
 \caption{\textbf{Bessel-zero scars.} \textbf{a)} 
 For several system sizes $N$, the fidelity suppression per site at the first revival $f_{\rm rev}$ of the driven chain approaches that of $O_2$ as $\omega$ increases. This value is roughly half that of the static PXP model. 
 The driven chain is at $\Delta_0=\omega$ and $\Delta_m/\omega=j_{1,1}$, the first zero of $J_1$. \textbf{b)} Half-chain entanglement entropy $S_{N/2}$ for $N=22$: $O_2$ shows larger oscillations than PXP, and the oscillations of the driven chain slow down as $\omega$ increases. In both panels, static PXP [Eq.~\eqref{eq:H_PXP}] is shown in grey, $O_2$ [Eq.~\eqref{eq:O2}] in red, and the driven chain [Eq.~\eqref{eq:H_PXP_drive}] in blue for several frequencies $\omega$.}
    \label{fig:O2}
\end{figure}

We next ask whether the driven Hamiltonian at Bessel zeros and $O_2$ produce high-quality scars. Since the revival fidelity decays exponentially with system size, we quantify scar quality by the fidelity suppression per site at the first revival, $f_{\rm rev}=-\ln(F_{\rm rev})/N$, where $F_{\rm rev}$ is the maximum of $\mathcal F(t)$ around the first revival (\cref{an:O2_local_form}). We compute $\mathcal F(t)$ with exact diagonalization (ED) up to $N=22$, and for the static Hamiltonians $O_2$ and $H_{\rm PXP}$ we use matrix-product-state (MPS) simulations up to $N=100$~\cite{hauschild2018efficient}. The MPS results show that $f_{\rm rev}$ has already converged at $N=22$, so ED suffices for the driven chain, whose slow revivals are challenging for MPS. As shown in~\cref{fig:O2}a, $O_2$ has roughly half the fidelity suppression per site of PXP, and the exact driven dynamics approaches the $O_2$ limit as $\omega$ increases. This confirms that the effective Hamiltonian captures the driven dynamics and shows that the drive improves the scar quality.

Another important quantity for characterizing quantum many-body scars is the half-chain entanglement entropy, $S_{N/2}$. Compared with thermalizing dynamics, scars typically exhibit a slower growth of entanglement entropy, often accompanied by pronounced oscillations that reflect their non-ergodic nature. As shown in \cref{fig:O2}b, the entanglement entropy of $O_2$ shows oscillations of larger magnitude, indicating that the semiclassical trajectory corresponding to this scar features larger entanglement than PXP. When measured in units of the respective revival periods, the entanglement growth rate is only moderately reduced, approximately $10\%$ slower than in the PXP model for $N=100$ (not shown). We also observe that the driven PXP model exhibits slower oscillations as the frequency increases, which is linked to longer revival times.

Finally, we discuss how these slow scars could be observed experimentally. Rydberg atom arrays are a natural platform, in which the periodically modulated detuning of \cref{eq:H_PXP_drive} has already been implemented~\cite{bluvstein2021controlling}. The PXP constraint arises from the Rydberg blockade, where the strong interaction between neighboring atoms prevents them from being excited simultaneously. However, the van der Waals interaction is finite and decays as $1/d^6$, so the blockade is imperfect and atoms two sites apart still interact. These imperfections are known to degrade scars~\cite{bernien2017probing,bluvstein2021controlling}. At the identified Bessel zeros, this is even more relevant: the drive suppresses the PXP dynamics to the small rate $|g_2|/\omega^2$, making the residual interactions comparable to, or larger than, the effective dynamics itself. Observing slow scars therefore requires suppressing the next-nearest-neighbor interaction, as is possible in arrays with alternating atomic species~\cite{anand2024dual} (see~\cref{an:rydberg}).

\section{Discussion}\label{sec:discussion}
We have introduced a generative model based on the VAE architecture that learns minimal representations of quantum dynamics directly from time series of projective measurements. After training, the VAE faithfully reproduces the dynamics within the training window and remains consistent beyond it. Thanks to its interpretable latent space, the model identifies the necessary observables that distinguish the different dynamical regimes present in the data. We have shown that these can go beyond known observables, allowing us to find an unexpected yet highly interesting regime for a chain of Rydberg atoms under the driven PXP Hamiltonian. 

These points, for which we derive a simple effective Hamiltonian, showcase slow, high-quality and highly non-ergodic many-body scars. This demonstrates the potential of VAEs to discover new quantum many-body scars. More generally, it would be interesting to apply this framework to search for new universal dynamical behavior, such as potentially new transport universality classes like super-diffusive transport~\cite{wei2022quantum, ljubotina2023superdiffusive} and its interplay with integrability~\cite{khemani2019signatures, choi2019emergent}, in Rydberg arrays and beyond. Our scalable and snapshot-based approach is particularly attractive for the analysis of two-dimensional systems from experimental data~\cite{lin2020quantum, desaules2026systematic, verde2026engineering, miao2026exact}, as the numerical simulation of dynamics remains limited to small systems or short times.

More broadly, this finding illustrates the central difficulty in analyzing time-resolved measurement data: identifying an observable that distinguishes the dynamical regimes across an experiment's parameter space. The VAE addresses precisely this problem. By compressing the data into a minimal latent space, it identifies the function of the input snapshots that serves as such an observable. Combining the VAE with symbolic regression, as in \cref{eq:fit}, then provides further insight into the nature of this observable.

The approach applies beyond the setting considered here. While here we varied Hamiltonian parameters, one could instead consider parametrized initial states. Likewise, irregular measurement times can be accommodated by passing such information to the encoder. Moreover, as shown in previous work, the VAE framework can handle a wide range of measurement data, from global measurements~\cite{moller2026learning} to randomized measurements such as classical shadows~\cite{de2026discovering, huang2020predicting}.

In summary, this work is a promising step in establishing representation learning as an efficient and general-purpose tool that guides physical analysis toward regions of large parameter spaces where little is known about their dynamics, and where good observables or order parameters are not yet available.

\bibliographystyle{unsrt} %apsrev4-2
\bibliography{bibiography}

\section*{Acknowledgments}

We sincerely thank Hannes Pichler for useful discussions.

This research was funded in part by the Austrian Science Fund (FWF) [SFB BeyondC F7102, DOI: 10.55776/F71; WIT9503323, DOI: 10.55776/WIT9503323 and DOI: 10.55776/COE1]. For open access purposes, the authors have applied a CC BY public copyright license to any author accepted manuscript version arising from this submission. This work was also supported by the European Union (ERC Advanced Grant, QuantAI, No. 101055129 and ERC Consolidator Grant, QMbeyondU No. 101229829). The views and opinions expressed in this article are however those of the author(s) only and do not necessarily reflect those of the European Union or the European Research Council — neither the European Union nor the granting authority can be held responsible for them.

\section*{Data availability}

The data and code used to produce the results of this paper are available in the Python \verb|qdisc| library~\cite{github_qdisc}. The neural networks have been implemented using Flax~\cite{Flax_Heek_2024}, which is based on JAX~\cite{JAX_James_2018}. The MPS simulations were performed using TeNPy~\cite{tenpy2024}.

\section*{Author contributions and AI declaration}

P.d.S., H.P.N., H.J.B., and G.M.-G.\ conceived the project. P.d.S., H.P.N., and G.M.-G.\ developed the methodology. M.S. provided input on the analysis and interpretation of the effective Hamiltonian found at the Bessel zeros. P.d.S.\ designed the architecture and wrote the base code of the ML model, which was then optimized and restructured with the assistance of a large language model (LLM). The van Vleck expansion was carried out with the assistance of an LLM and verified independently by the authors, analytically and with a dedicated Python library~\cite{venkatraman2022static}.  The ED code was written by an LLM and was checked by the authors. All authors discussed the formal analysis and wrote the manuscript, using an LLM and translation tools to refine the language. The authors take full responsibility for the content.

%%%%%%%%%%%%%%%%%%%%%%%%%%%%%%%%%%%%%%%%%%%%%%%%%%%%%%%%%%%%%%%%%%%%%%%%%%%%%%%
%%%%%%%%%%%%%%%%%%%%%%%%%%%%%%%%%%%%%%%%%%%%%%%%%%%%%%%%%%%%%%%%%%%%%%%%%%%%%%%
% APPENDIX
%%%%%%%%%%%%%%%%%%%%%%%%%%%%%%%%%%%%%%%%%%%%%%%%%%%%%%%%%%%%%%%%%%%%%%%%%%%%%%%
%%%%%%%%%%%%%%%%%%%%%%%%%%%%%%%%%%%%%%%%%%%%%%%%%%%%%%%%%%%%%%%%%%%%%%%%%%%%%%%

%\onecolumngrid

\begin{figure*}[!t]
    \centering
    \includegraphics[width=1.\linewidth]{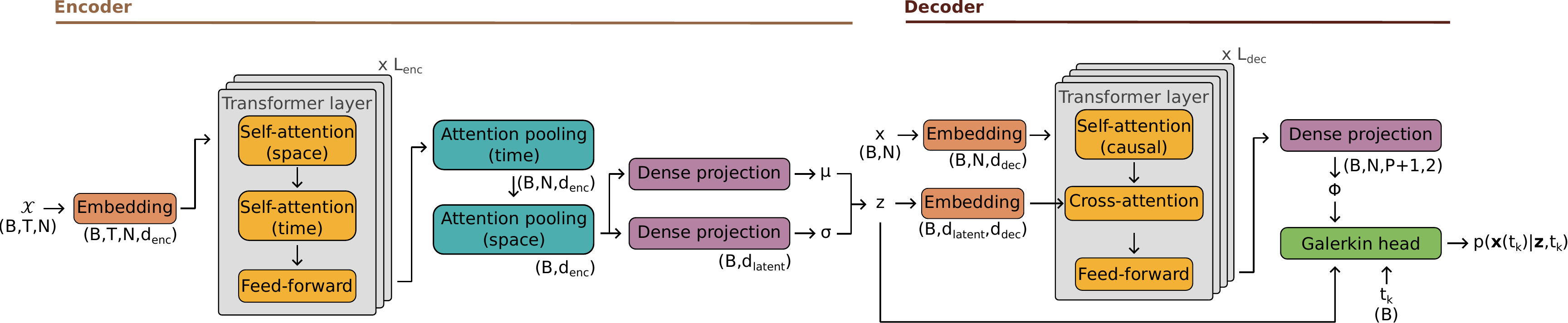}
    \caption{\textbf{Neural-network architecture of the VAE.} Details of the architecture used to construct the encoder and the decoder of the VAE. The shape of the output is shown below the modules that change it.  
    }
    \label{fig:archi}
\end{figure*}

%\onecolumn
\newpage

\appendix
\crefalias{section}{appendix}
\crefalias{subsection}{subappendix}
\crefalias{subsubsection}{subsubappendix}

\section{Neural-network architectures}\label{an:NN_archi}

In this appendix, we provide further details on the architecture of the neural networks used for the encoder and decoder of the VAE.

For both datasets, the VAE has a latent dimension of $d_{\mathrm{latent}}=5$, a transformer encoder, and an autoregressive transformer decoder. All transformer layers are pre-normalized~\cite{xiong2020layer}, use rotary position encodings that are periodic in the site index~\cite{su2024roformer}, and have a gated-GELU feed-forward block~\cite{shazeer2020glu}. The entire architecture is summarized in~\cref{fig:archi}. A key feature of the current architecture, compared to previous proposals on VAEs for time-independent snapshots of quantum systems~\cite{de2025interpretable, de2026discovering}, is its ability to handle an input time sequence $\mathcal{X}$ of snapshots and output the measurement distribution at an arbitrary time $t$.

\paragraph*{Encoder.}
An embedding layer first maps the input to the model dimension $d_{\mathrm{enc}}=8$. The result is passed through $L_{\mathrm{enc}}=2$ transformer layers, each alternating attention over the spatial and time dimensions, before being pooled over both dimensions. Two dense layers then predict the mean $\mu_i$ and the log-variance $\log(\sigma_i^2)$, from which the latent variable $z_i\sim \mathcal{N}(\mu_i, \sigma_i^2)$ is sampled.

\paragraph*{Decoder.}
Two embedding layers map $\mathbf{x}$ and $\mathbf{z}$ to the model dimension $d_{\mathrm{dec}}=32$. They are followed by $L_{\mathrm{dec}}$ transformer layers that alternate between multi-head self-attention and cross-attention, with $L_{\mathrm{dec}}=3$ (6) for the TFIM (driven PXP) dataset and 8 heads in both cases. Self-attention uses a causal mask to make the decoder autoregressive, while cross-attention uses the $\mathbf{z}$-embedding as context. A dense layer then maps the result to $P+1$ site-resolved basis vectors $\bm{\phi}^{(p)}_i$, with $P=7$. The decoder handles time through its last module, a damped Galerkin head~\cite{sinibaldi2026time}:
\begin{gather}
\bm{\ell}_i(t)=\bm{\phi}_i^{(0)}+\sum_{p=1}^{P}c_p(t)\,\bm{\phi}_i^{(p)},\label{eq:galerkin}\\
  c_p(t)=\sum_{r=1}^{K}\Big[e^{-\gamma_r t}\big(A_{pr}\cos\nu_r t+B_{pr}\sin\nu_r t\big)-A_{pr}\Big].\nonumber%\label{eq:coeff_galerkin}
\end{gather}
The amplitudes $A_{pr},B_{pr}$, the decay rates $\gamma_r$ and the frequency shifts $\delta_r$ are predicted by dense layers acting on the feature vector $\bm{f}=\mathrm{SiLU}(\bm{W}_f\mathbf{z}+\bm{b}_f)$, where $\bm{W}_f$ and $\bm{b}_f$ are trainable parameters. The decay rates are $\gamma_r=\mathrm{softplus}[\mathrm{Dense}(\bm{f})]$, initialized to $\gamma_r\approx 10^{-3}$ (for the TFIM dataset) and  $\gamma_r\approx 10^{-1}$ (for the driven PXP dataset), and the frequencies are $\nu_r=\nu_r^0\exp[1.5\tanh(\delta_r/1.5)]$, with $\nu^0_r$ logarithmically spaced between $2\pi/20$ and $2\pi/0.5$. The frequencies are sorted in increasing order to remove the permutation symmetry between modes, and $(\gamma_r,A_{pr},B_{pr})$ are permuted accordingly.

Finally, the conditional probabilities (see~\cref{eq:conditional_proba}) are  $p(x_i\,|\,x_{<i},\mathbf{z},t)=\mathrm{softmax}\,\bm{\ell}_i(t)$.

Equation~\eqref{eq:galerkin} restricts the time dependence of the conditional probabilities to a finite sum of damped oscillations, with frequencies, decay rates and amplitudes set by $\mathbf z$. This choice determines both the strengths and the limits of extrapolation. When the dynamics beyond the training window is spanned by modes already visible within it, the decoder extrapolates reliably. When a feature never appears within the window, the extrapolation is not constrained by the data. A monotonic decay, for instance, is represented equally well by a damped mode ($\gamma_r>0$) and by a slow oscillation. Extrapolation should therefore be read as a consistency check of the representation, not as a prediction of unseen physics.

\section{Additional results on the quench of the transverse-field Ising chain} \label{an:TFIM}

In this appendix, we present additional results on the quench of the transverse-field Ising chain (\cref{sec:TFIM} in the main text). 

\begin{figure}[h]
    \centering
    \includegraphics[width=0.65\linewidth]{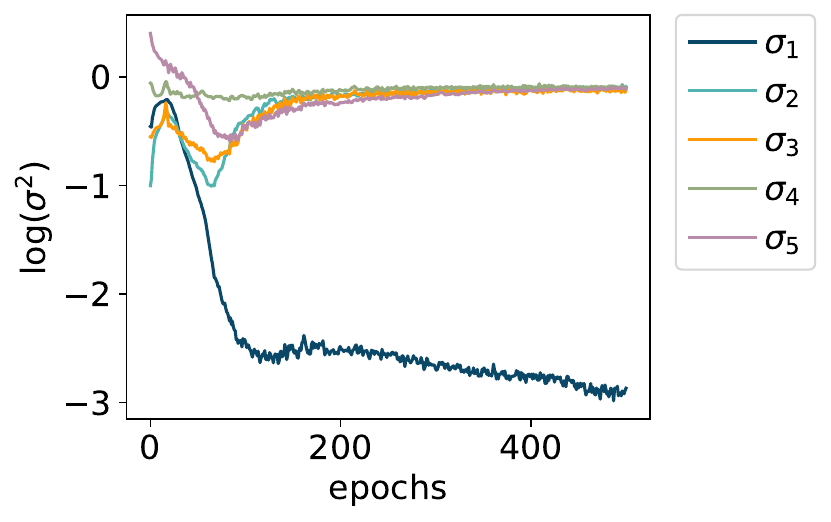}
    \caption{\textbf{TFIM training.} Logarithm of the variance $\sigma_i^2$ of the latent neurons $z_i$ during the training of the VAE on the TFIM dataset.}
    \label{fig:TFIM_training}
\end{figure}

\Cref{fig:TFIM_training} shows the evolution of the logarithm of the latent variances $\log(\sigma_i^2)$ during the training of the VAE used in the main text. We see that the model quickly learns to encode information in a single latent variable ($z_1$), whose log-variance becomes negative, while those of the other four approach zero. Training was performed using a regularization weight $\beta=0.15$, batches of 750 time series and a total of $K=8$ frequencies in the Galerkin head (\cref{eq:galerkin}). 

\begin{figure}[h]
    \centering
    \includegraphics[width=1.\linewidth]{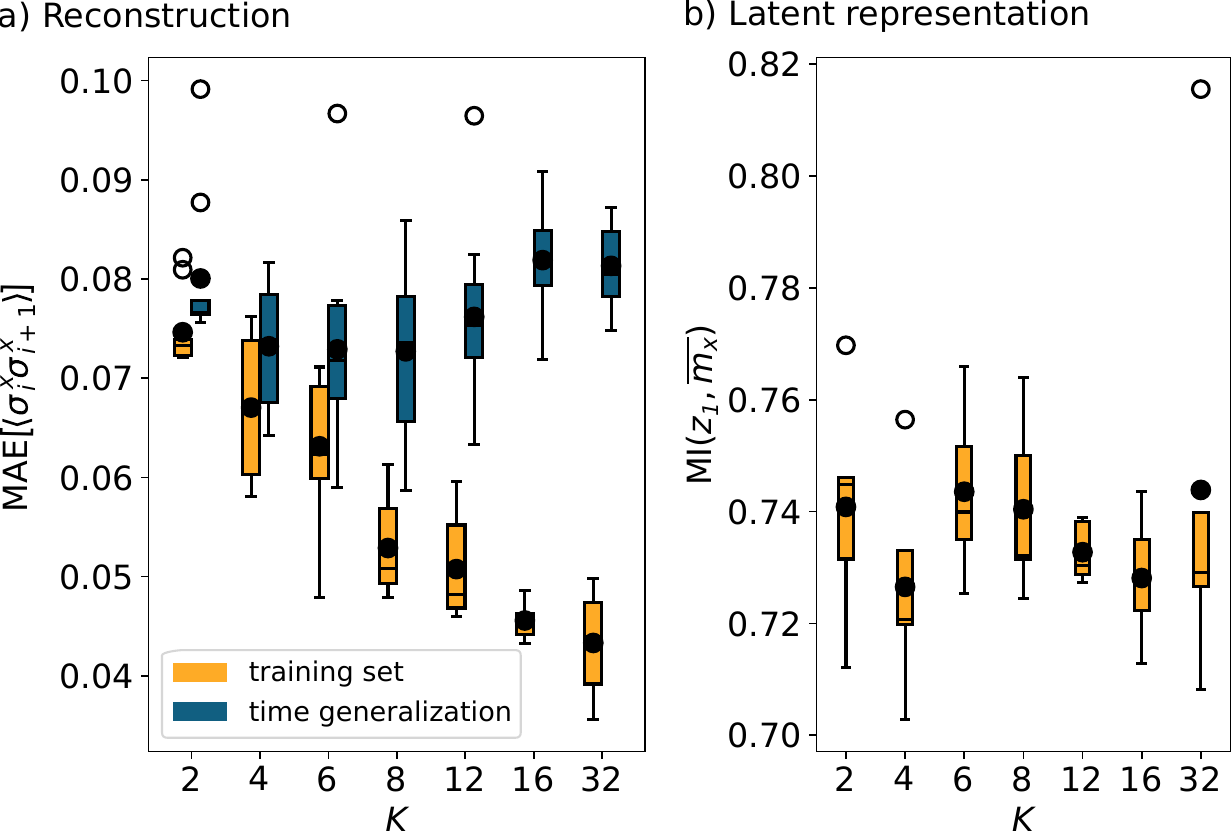}
    \caption{\textbf{Influence of the number of modes $\mathbf{K}$.} Effect of the number of modes $K$ used by the decoder of VAEs trained on the TFIM dataset. \textbf{a)} Mean absolute error (MAE) on the reconstructed nearest-neighbor correlator $\langle\sigma^x_i\sigma^x_{i+1}\rangle$ for time series in the training set (orange), and for unseen times (interpolation and extrapolation, blue). \textbf{b)} Normalized mutual information (MI) between $z_1$ and $\overline{m_x}$. For each $K$, 10 VAEs were trained with different initializations and different partitions of the dataset into batches.}
    \label{fig:TFIM_ModeScan}
\end{figure}

We also investigated the effect of $K$ on the latent representation and the reconstruction. \Cref{fig:TFIM_ModeScan}a shows that the reconstruction error within the training window decreases with $K$ while the reconstruction for longer times has an optimum around $K\approx4$--$8$. This is similar to the usual under/over-parametrization trade-off of neural networks. For low $K$, the Galerkin head of \cref{eq:galerkin} is not expressive enough to capture the properties of the dataset, while for large $K$, the additional modes overfit the training data within the training window but fail to capture the correct behavior beyond it. Apart from $K$, all models were trained with the same hyperparameters. Importantly, \cref{fig:TFIM_ModeScan}b shows that the latent representation is stable across $K$ and across 10 random initializations, as quantified by the normalized mutual information (MI) between $z_1$ and $\overline{m_x}$. To compute the MI we discretize the mean $\mu_1$ of $z_1$ and $\overline{m_x}$ into 20 bins and extract the resulting empirical distributions. We divide the MI by the mean entropy such that the resulting metric is normalized. It vanishes for independent variables and equals 1 only when the binned variables determine each other.

\section{Additional results on the driven Rydberg chain} \label{an:PXP}

In this appendix, we present additional results on the driven Rydberg chain (\cref{sec:PXP} in the main text). 

\subsection{Training} \label{an:PXP_training}

\begin{figure*}[t]
    \centering
    \includegraphics[width=0.9\linewidth]{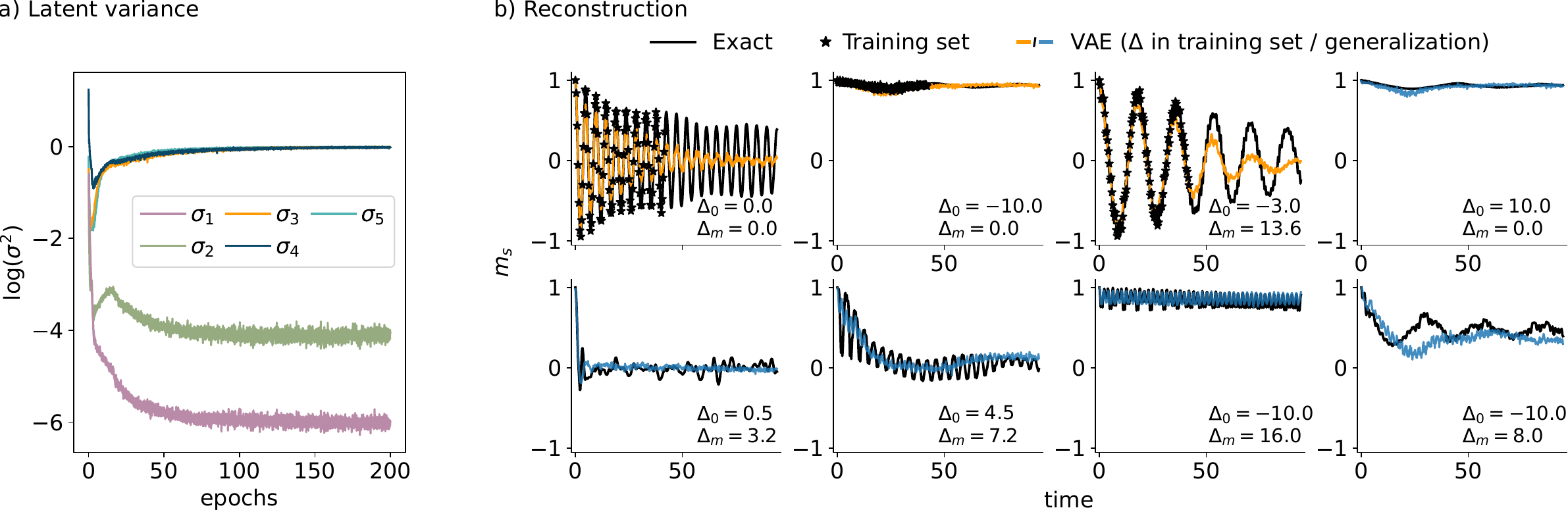}
    \caption{\textbf{Driven PXP: training and reconstruction.}  \textbf{a)} Logarithm of the variance $\sigma_i^2$ of the latent neurons $z_i$ during the training of the VAE. \textbf{b)} Reconstruction of the staggered magnetization for drive parameters included in the training set (orange) and drive parameters not seen during training (blue).}
    \label{fig:PXP_training_and_recon}
\end{figure*}

To test how well the VAE generalizes, we construct the training set from a few chosen regions of the parameter space (dashed rectangles in \cref{fig:PXPdriven}a, bottom). \Cref{fig:PXP_training_and_recon}a shows the log-variances $\log(\sigma_i^2)$ of the latent neurons during the training of the model used in the main text. The model quickly encodes information in two latent neurons, $z_1$ and $z_2$, whose log-variances become negative, while those of the other three neurons approach zero. Training used a regularization weight $\beta=0.07$, batches of 500 time series, and $K=16$ frequencies. To assess how well the VAE reconstructs the data, we encode 500 time series per drive parameter and, from the predicted latent variables, sample 500 time series from the decoder, including at times beyond the training window. \Cref{fig:PXP_training_and_recon}b shows the resulting staggered magnetization. Although the decoder underestimates the oscillation amplitudes, it accurately captures their frequencies and the overall dynamics, also for drive parameters not seen during training. This shows that the VAE interpolates accurately in parameter space.

\begin{figure*}[t]
    \centering
    \includegraphics[width=1.\linewidth]{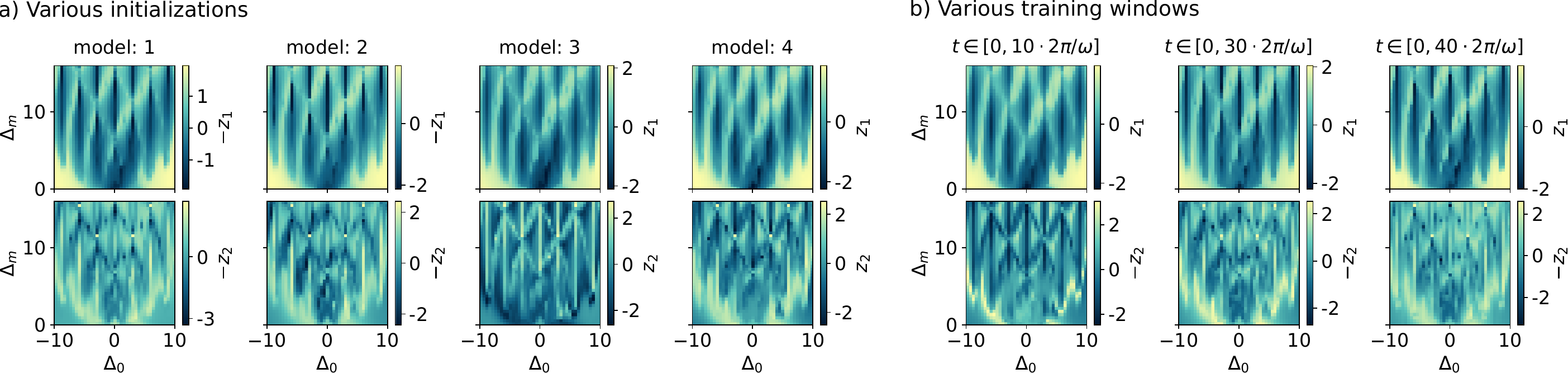}
    \caption{\textbf{Driven PXP: Robustness of the latent representation.} \textbf{a)} Latent representation of four additional VAEs trained with different initializations. All models are trained with the same hyperparameters and with different random partitions of the dataset into batches. \textbf{b)} Latent representation of VAEs trained on various time windows. All models are trained with the same initialization, the same number of time steps and the same hyperparameters. Signs of some latent neurons are flipped for comparison.}
    \label{fig:PXP_robu}
\end{figure*}

To assess the robustness of the representation, we train four additional VAEs with the same hyperparameters but different initializations and different random partitions of the dataset into batches. All reach similar reconstruction losses and learn similar latent representations, up to a global sign (\cref{fig:PXP_robu}a). Importantly, they all highlight the Bessel zeros in their second active latent neuron. Interestingly, the third model encodes the vertical stripes on the resonance lines in $z_2$, which makes the Bessel zeros less pronounced. Improving the disentanglement of the latent representation, e.g., with additional regularizers~\cite{chen2018isolating} or acting closer to experimental settings~\cite{munoz2026disentanglement}, is an active area of research, and its application to quantum dynamics is left for future work.

We also examine the representations learned by the VAE when trained on various time windows (\cref{fig:PXP_robu}b). For a shorter window ($t\in[0,10\cdot 2\pi/\omega]$), the vertical resonance lines are encoded in $z_2$ and the Bessel zeros are not highlighted. This is expected, since within such a short window the transfer to the anti-Néel state has not yet occurred and the dynamics appears thermal. For longer training windows, $t\in[0,30\cdot 2\pi/\omega]$ and $t\in[0,40\cdot 2\pi/\omega]$, the VAE learns a representation similar to the one presented in the main text ($t\in[0,20\cdot 2\pi/\omega]$), up to a global sign. In particular, they all highlight the Bessel zeros. These models are trained with the same number of time steps, the same hyperparameters and all learned to use two active latent neurons.

\subsection{Symbolic regression} \label{an:PXP_SR}

\begin{figure}[h]
    \centering
    \includegraphics[width=1.\linewidth]{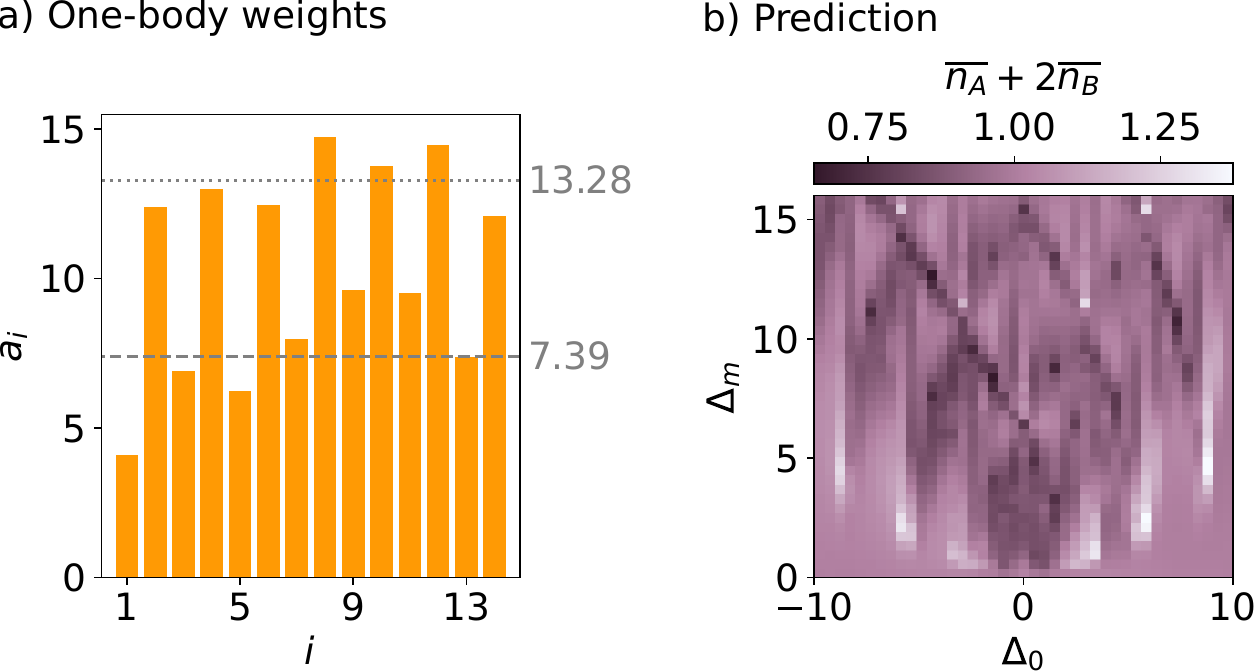}
    \caption{\textbf{Driven PXP: Regression results.} \textbf{a)} Optimized one-body weights $a_i$ characterizing the second active latent neuron of the VAE trained on the driven PXP dataset. Their average values for sublattice $A$ (odd sites $i=2j+1$) and sublattice $B$ (even sites $i=2j$) are shown in grey. \textbf{b)} The extracted observable $\overline{n_{A}} + 2\overline{n_{B}}$ across the parameter space with $\overline{n_{A,B}}$ being the time average of the occupation density on sublattice $A,B$.}
    \label{fig:PXP_SR}
\end{figure}

We now detail the symbolic regression used to characterize the second active latent neuron. A general strategy for identifying latent encodings with symbolic methods is to define an objective (classification or direct fit) and a set of candidate expressions~\cite{de2026discovering}. One typically starts with a small set, or a simple ansatz, and increases its complexity if the objective is not reached. Here, the objective is to predict $z_2$ from the input time series, using the linear ansatz of \cref{eq:fit}. The one-body weights $a_i$ and the constant $b$ are optimized to minimize the mean squared error. The fitted weights (\cref{fig:PXP_SR}a) all have the same sign and take approximately two values, one on sublattice $A$ (occupied in $|Z_2\rangle$) and one on sublattice $B$, with $a_B\approx2a_A$. Hence, $z_2$ tracks the observable $\overline{n_{A}} + 2\overline{n_{B}}$, where $\overline{n_{A,B}}$ is the time-averaged occupation density on sublattice $A,B$. This observable captures the overall behavior of the latent neuron and, in particular, highlights the thermalizing regions and the isolated slow-scar points at the Bessel zeros (\cref{fig:PXP_SR}b).

\section{High-frequency expansion at Bessel zeros}\label{an:vanvleck}
 
In this appendix, we derive the effective Hamiltonian of Eqs.~\eqref{eq:HF_vanVleck} and~\eqref{eq:O2} in the main text.
 
\subsection{Rotating frame and Fourier components}

We first express the driven PXP Hamiltonian in the co-rotating frame, which will be convenient for deriving its Fourier decomposition. 
 
We write $s^\pm_j=P_{j-1}\sigma^\pm_jP_{j+1}$ for the constrained raising and lowering operators, with $\sigma^+_j=|1\rangle_j\langle0|_j$ and $\sigma^-_j=|0\rangle_j\langle1|_j$, so that $H_{\rm PXP}=S^++S^-$ with $S^\pm=\sum_js^\pm_j$. We also define the excitation number as $\mathcal N=\sum_jn_j$, which obeys $[\mathcal N,S^\pm]=\pm S^\pm$. Let $n$ be the integer closest to $\Delta_0/\omega$, $\delta=\Delta_0-n\omega$, $\alpha=\Delta_m/\omega$, and
\begin{equation*}
\eta(t)=n\omega t+\alpha\sin\omega t,\qquad \dot\eta(t)=n\omega+\Delta_m\cos\omega t .
\end{equation*}
The transformation $|\psi(t)\rangle=V(t)|\psi_I(t)\rangle$ with $V(t)=e^{-i\eta(t)\mathcal N}$ leads to the following Hamiltonian,
\begin{equation*}%\label{eq:app_HI}
\begin{split}
H_I(t)&=V^\dagger HV-iV^\dagger\dot V\\
&=e^{i\eta(t)}S^++e^{-i\eta(t)}S^-+\delta\,\mathcal N,
\end{split}
\end{equation*}
where we used $e^{i\eta\mathcal N}S^\pm e^{-i\eta\mathcal N}=e^{\pm i\eta}S^\pm$.

Two properties make this frame convenient. First, $V(0)=V(2\pi/\omega)=\mathds{1}$, so that the Floquet Hamiltonian is unchanged. Second, $V(t)$ is diagonal in the occupation basis, so that the $\sigma_i^z$ snapshots used in the main text have the same statistics in both frames at all times.

The Jacobi--Anger expansion,
\begin{equation*}
e^{i\alpha\sin x}=\sum_{m\in\mathbb Z}J_m(\alpha)e^{imx},
\end{equation*}
gives the Fourier decomposition
\begin{equation}\label{eq:app_hq}
\begin{gathered}
H_I(t)=\sum_{q\in\mathbb Z}h_q\,e^{iq\omega t},\qquad a_q=J_{q-n}(\alpha),\\
h_q=a_q\,S^++a_{-q}\,S^-+\delta\,\mathcal N\,\delta_{q,0}.
\end{gathered}
\end{equation}
Since the $a_q$ are real, $h_{-q}=h_q^\dagger$.

\subsection{Van Vleck expansion}
 
To perform the expansion, we decompose the evolution as $U_I(t_2,t_1)=e^{-i\mathcal{K}(t_2)}e^{-iH_{\rm eff}(t_2-t_1)}e^{i\mathcal{K}(t_1)}$, with a time-independent effective Hamiltonian $H_{\rm eff}=\sum_kH^{(k)}$ and a $2\pi/\omega$-periodic Hermitian kick operator $\mathcal{K}(t)$ describing the micromotion. Both are expanded in powers of $1/\omega$, $H^{(k)}=\mathcal O(\omega^{-k})$. The first orders of the expansion read~\cite{eckardt2015high}
\begin{align}
H^{(0)}&=h_0, \qquad
H^{(1)}=\sum_{q\geq1}\frac{[h_q,h_{-q}]}{q\,\omega}, \label{eq:app_H01}\\
H^{(2)}&=\sum_{q\neq0}\frac{[[h_q,h_0],h_{-q}]}{2q^2\omega^2}\notag\\
&\quad+\sum_{q\neq0}\,\sum_{q'\neq0,q}\frac{[[h_q,h_{q'-q}],h_{-q'}]}{3qq'\omega^2}, \label{eq:app_H2}\\
\mathcal{K}(t)&=\sum_{q\neq0}\frac{h_q\,e^{iq\omega t}}{iq\omega}+\mathcal O(\omega^{-2}). \label{eq:app_K}
\end{align}

\subsection{Zeroth and first orders}
 
On the resonance line ($\delta=0$), we use that $a_0=J_{-n}(\alpha)=(-1)^nJ_n(\alpha)$ to get
\begin{equation}\label{eq:app_H0}
H^{(0)}=(-1)^nJ_n(\alpha)\,H_{\rm PXP},
\end{equation}
which vanishes at the zeros of $J_n$.
 
For the first order, $[S^\pm,S^\pm]=0$ implies $[h_q,h_{-q}]=(a_q^2-a_{-q}^2)\,C$, with
\begin{equation*}
C=[S^+,S^-].
\end{equation*}
Re-indexing the sum, the prefactor of $C$ becomes $\omega^{-1}\sum_{m\neq-n}J_m(\alpha)^2/(m+n)$. We can then use the identity $\sum_{m\in\mathbb Z}J_m(\alpha)^2/(m+\nu)=\pi J_\nu(\alpha)J_{-\nu}(\alpha)/\sin(\pi\nu)$ which holds for non-integer $\nu$. Setting $\nu=n+\epsilon$, the $m=-n$ term carries the pole at $\epsilon\to0$; subtracting it, the remainder involves the derivative of $J_\nu$ with respect to its order,
\begin{align*}
\sum_{m\neq -n} \frac{J_m(\alpha)^2}{m+n} ={}& J_{-n}(\alpha)\Big[(-1)^n\partial_\nu J_\nu(\alpha)\big|_{\nu=n} \\
& -\partial_\nu J_\nu(\alpha)\big|_{\nu=-n} \Big ].
\end{align*}

Using two identities from Ref.~\cite{lozier2003nist} (§10.15.3 and §10.2.4), we get
\begin{align*}
H^{(1)}& = \frac{J_n(\alpha)R_n(\alpha)}{\omega}C \\
R_n(\alpha)& = n!\sum_{k=0}^{n-1}\frac{(2/\alpha)^{n-k}J_k(\alpha)}{(n-k)\,k!}.
\end{align*}
For every $n$, the first order is proportional to $J_n(\alpha)$ and therefore vanishes at a zero of $J_n$. 
 
Computing the commutator and using $P_j\sigma_j^+=\sigma_j^-P_j=0$ gives 
\begin{equation*}
C=\sum_jP_{j-1}\sigma_j^zP_{j+1}+\sum_j\big(P_{j-1}\sigma^+_j\sigma^-_{j+1}P_{j+2}+\mathrm{h.c.}\big).
\end{equation*}

\subsection{Second order at a zero of $J_n$}
 
At a zero of $J_n$, we have $h_0=0$, and only the second sum of Eq.~\eqref{eq:app_H2} contributes. Every inner commutator is proportional to $C$, $[h_m,h_k]=(a_ma_{-k}-a_{-m}a_k)\,C$, so that
\begin{equation*}
H^{(2)}=\frac{1}{\omega^2}\Big(b_1\,[C,S^+]+b_2\,[C,S^-]\Big),
\end{equation*}
with real coefficients $b_{1,2}$. Because $C$ is Hermitian, $[C,S^+]^\dagger=-[C,S^-]$, and the hermiticity of $H^{(2)}$ requires $b_1=-b_2$. Hence
\begin{equation}\label{eq:app_g2}
\begin{gathered}
H^{(2)}=\frac{g_2(\alpha)}{\omega^2}\,O_2,\qquad O_2=\tfrac16\,[C,S^+-S^-],\\
g_2=2\sum_{q\neq0}\sum_{q'\neq0,q}
\frac{\big(a_qa_{q-q'}-a_{-q}a_{q'-q}\big)\,a_{-q'}}{q\,q'},
\end{gathered}
\end{equation}
with $a_q=J_{q-n}(\alpha)$ as in Eq.~\eqref{eq:app_hq}. The operator $O_2$ does not depend on $n$ or $\alpha$, only the rate $g_2$ does (see \cref{tab:g2}).
Since $O_2$ contains three flip operators, restoring the Rabi frequency $\Omega$ gives the rate $g_2(\Omega/2)^3/\omega^2$. In strong-drive perturbation theory, which counts powers of $\Omega$, the same term therefore appears at third order~\cite{mukherjee2020dynamics,roy2026dressed}.
 
\begin{table}[t]
\caption{\label{tab:g2}Second-order rate $g_2$ of Eq.~\eqref{eq:app_g2} at the $k$-th zero $j_{n,k}$ of $J_n$. The last column gives the corresponding resonance line $\Delta_0=n\omega$ and amplitude $\Delta_m$ at $\omega=3$. The values of $\Delta_m$ differ slightly from those in the main text because of the grid resolution of the parameter scan.}
\begin{ruledtabular}
\begin{tabular}{lccc}
zero & $\alpha$ & $g_2$  & $(\Delta_0,\Delta_m)$ at $\omega=3$ \\
\hline
$j_{0,1}$ & 2.405 & $-1.812$ & $(0,\,7.2)$ \\
$j_{1,1}$ & 3.832 & $\phantom{-}1.073$ & $(\pm3,\,11.5)$ \\
$j_{2,1}$ & 5.136 & $-0.778$ & $(\pm6,\,15.4)$ \\
$j_{3,1}$ & 6.380 & $\phantom{-}0.615$ & $(\pm9,\,19.1)$ \\
$j_{1,2}$ & 7.016 & $-0.507$ & $(\pm3,\,21.0)$ \\
\end{tabular}
\end{ruledtabular}
\end{table}

The sign of $g_2$ does not affect the Néel-state dynamics. Since $O_2$ changes $\mathcal N$ by $\pm1$, it anticommutes with $\Gamma=(-1)^{\mathcal N}$. As $|Z_2\rangle$ is an eigenstate of $\Gamma$, $\langle Z_2|e^{-iO_2t}| Z_2\rangle=\langle Z_2|e^{iO_2t}| Z_2\rangle$, and the return probability depends only on $|g_2|t/\omega^2$.

We note that the zero on the line $\Delta_0=0$ ($\Delta_m\simeq7.2$) hosts the same effective Hamiltonian (\cref{tab:g2}). Nevertheless, its larger rate $|g_2|$ yields a faster Néel-to-anti-Néel transfer, so that the dynamics resembles an ordinary scar and $z_2$ shows no peak~\cite{perciavalle2026floquet}.

\subsection{Local form of $O_2$} \label{an:O2_local_form}
 
We now evaluate the commutator in Eq.~\eqref{eq:app_g2}. We split $C= D+\mathcal{T}$ with $D$ its diagonal part and $\mathcal{T}$ its hopping part.
A direct calculation gives
\begin{equation}\label{eq:app_DS}
[ D,S^+]=\sum_k\big(2+P_{k-2}+P_{k+2}\big)s^+_k,
\end{equation}
and
\begin{equation}\label{eq:app_TS}
[\mathcal T,S^+]=\sum_ks^+_k\big(P_{k-2}+P_{k+2}\big)-2\sum_i\Pi_i,
\end{equation}
where $\Pi_i=P_{i-1}\sigma^+_i\sigma^-_{i+1}\sigma^+_{i+2}P_{i+3}$.

Adding Eqs.~\eqref{eq:app_DS} and~\eqref{eq:app_TS}, using $P_j=1-n_j$, $[C,S^-]=-[C,S^+]^\dagger$, and $s^+_k+s^-_k=P_{k-1}\sigma^x_kP_{k+1}$, we finally obtain
\begin{equation}\label{eq:app_O2local}
\begin{split}
O_2={}&\sum_k P_{k-1}\sigma^x_kP_{k+1}\Big(1-\frac{n_{k-2}+n_{k+2}}{3}\Big)\\
&-\frac13\sum_i\big(\Pi_i+\Pi_i^\dagger\big),
\end{split}
\end{equation}
which is Eq.~\eqref{eq:O2}. As discussed in the main text, its first term is a known scar-stabilizing deformation~\cite{choi2019emergent}, whereas its combination with the second term has not been analyzed. To assess how the two terms combine, we weight them independently,
\begin{equation}
\begin{split}
\tilde O_2 (w_1,w_2)={}&H_{\text{PXP}} - w_1\sum_k P_{k-1}\sigma^x_kP_{k+1}(n_{k-2}+n_{k+2})\\
&- w_2\sum_i\big(\Pi_i+\Pi_i^\dagger\big).
\end{split}
\end{equation}
Setting $w_1=w_2=1/3$ recovers the operator $O_2$, and setting $w_1=0.093$ and $w_2=0$ recovers the operator of Choi et al. (Ref.~\cite{choi2019emergent}, after rescaling the overall PXP term), which yields near-perfect revivals.

\begin{figure}[h]
    \centering
    \includegraphics[width=0.65\linewidth]{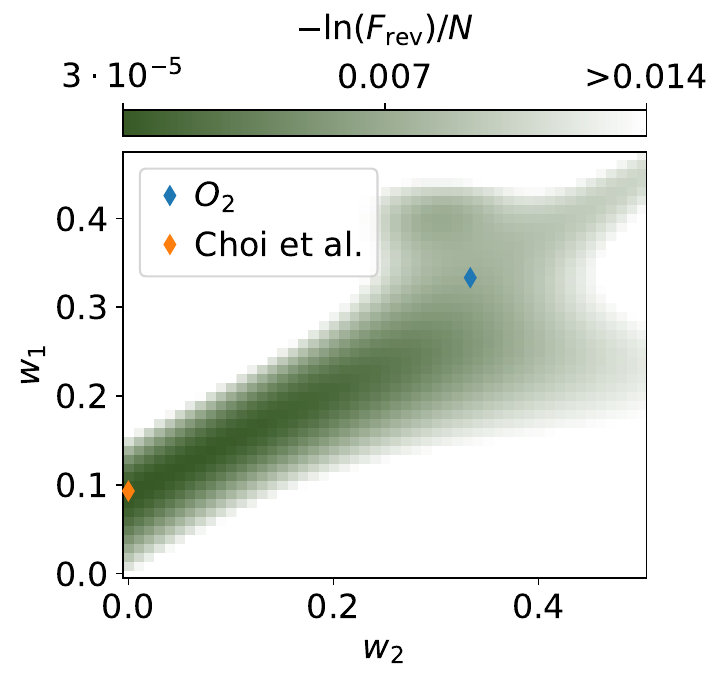}
    \caption{\textbf{Weighting the terms of $\mathbf{O_2}$.} Scan of the fidelity suppression per site at the first revival $f_{\mathrm{rev}}=-\ln(F_{\mathrm{rev}})/N$, on a ring of size $N=22$ for various weights $w_{1,2}$ of the two additional terms in $O_2$. Green regions have $f_{\mathrm{rev}}$ below that of the static PXP model ($\approx0.014$). The point corresponding to the operator found by Choi et al.~\cite{choi2019emergent} is marked in orange and $O_2$ is marked in blue.}
    \label{fig:PXP_w1w2_scan}
\end{figure}

We perform a scan of the fidelity suppression per site at the first revival, $f_{\mathrm{rev}}=-\ln(F_{\mathrm{rev}})/N$, with $F_{\rm rev}$ being the first-revival fidelity. We compute $\mathcal F(t)=|\langle Z_2|\psi(t)\rangle|^2$ using exact diagonalization (ED) on a ring of size $N=22$ and extract $F_{\rm rev}$ by fitting a parabola to the three points neighboring the first revival and taking its maximum. We observe that the point $(w_1, w_2) = (0.093, 0)$ of Choi et al.\ corresponds to a minimum of $f_{\mathrm{rev}}$ on the line $w_2=0$ (\cref{fig:PXP_w1w2_scan}). Interestingly, this minimum extends to $w_2>0$, forming a diagonal valley that reaches $O_2$, where the revival fidelity is lower than at the Choi et al.\ point but higher than for the static PXP model. The underlying mechanism by which the second term, $w_2>0$, compensates for the excess of the first term, $w_1>0.093$, is an interesting question left for future investigation.

\subsection{Spectrum of $O_2$}

\begin{figure}[h]
    \centering
    \includegraphics[width=1.\linewidth]{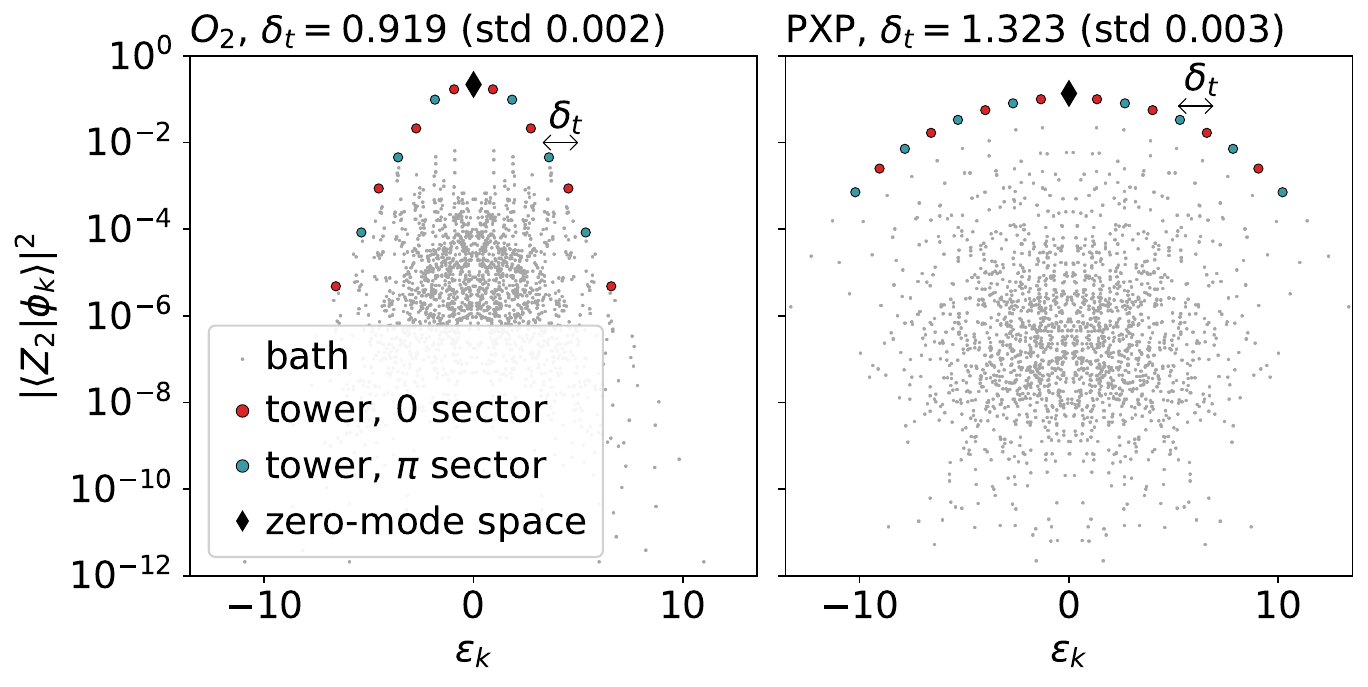}
    \caption{\textbf{$\mathbf{O_2}$ and PXP spectra.} Overlap between the eigenstates $\phi_k$ and the Néel state $|Z_2\rangle$ as a function of the eigenenergies $\epsilon_k$ for $O_2$ (left) and the PXP model (right). The weighted average distance between tower states, $\delta_t$, is given alongside its standard deviation. Results are obtained for the momentum-$0$ and momentum-$\pi$ sectors.}
    \label{fig:PXP_spectrum}
\end{figure}

Quantum many-body scars originate from an anomalously large overlap of the initial state with a set of eigenstates, the tower states. We visualize this by computing the spectrum of $O_2$ with ED on an $N=22$ ring, in the momentum-$0$ and momentum-$\pi$ sectors, which host the tower states (\cref{fig:PXP_spectrum}). The quality of the revivals depends on how evenly the tower states are spaced. We therefore extract their mean spacing $\delta_t$ from a least-squares fit weighted by the overlaps. Compared to the PXP model, the $O_2$ tower carries more weight (summed over the tower states, $0.92$ versus $0.81$), consistent with the enhanced revivals.

\section{Bessel-zero scars in Rydberg arrays}
\label{an:rydberg}

In this appendix, we discuss the experimental feasibility of observing the Bessel-zero scars. Rydberg atom arrays are a natural platform to simulate the PXP model. They realize the Hamiltonian
\begin{equation}
    H_{\text{Ryd}}(t) =  \sum_{i<j}V_{ij}n_in_j + \frac{\Omega}{2}\sum_i \sigma_i^x + \Delta(t)\sum_i n_i,
\end{equation}
where $\Omega$ is an effective Rabi frequency and $V_{ij}=C_6/d_{ij}^{6}$ is the repulsive van der Waals interaction, with $d_{ij}$ the distance between atoms $i$ and $j$, which can be experimentally tuned. 

The PXP model (see~\cref{eq:H_PXP}) can effectively be simulated by energetically suppressing simultaneous excitation of nearest neighbors, $V_{i,i+1}=:V_1 \gg \Omega$. However, increasing $V_1$ accentuates the effect of the $d^{-6}$ tails through the next-nearest-neighbor interaction $V_{i,i+2}=:V_2=V_1/64$. Experimentally, PXP scars have been realized by balancing these two effects: imperfect blockade (from $V_1<\infty$) and long-range interaction (from $V_2>0$). These are the two contributions to the scar decay identified in Ref.~\cite{bluvstein2021controlling}. 

\begin{figure}[h]
    \centering
    \includegraphics[width=1.\linewidth]{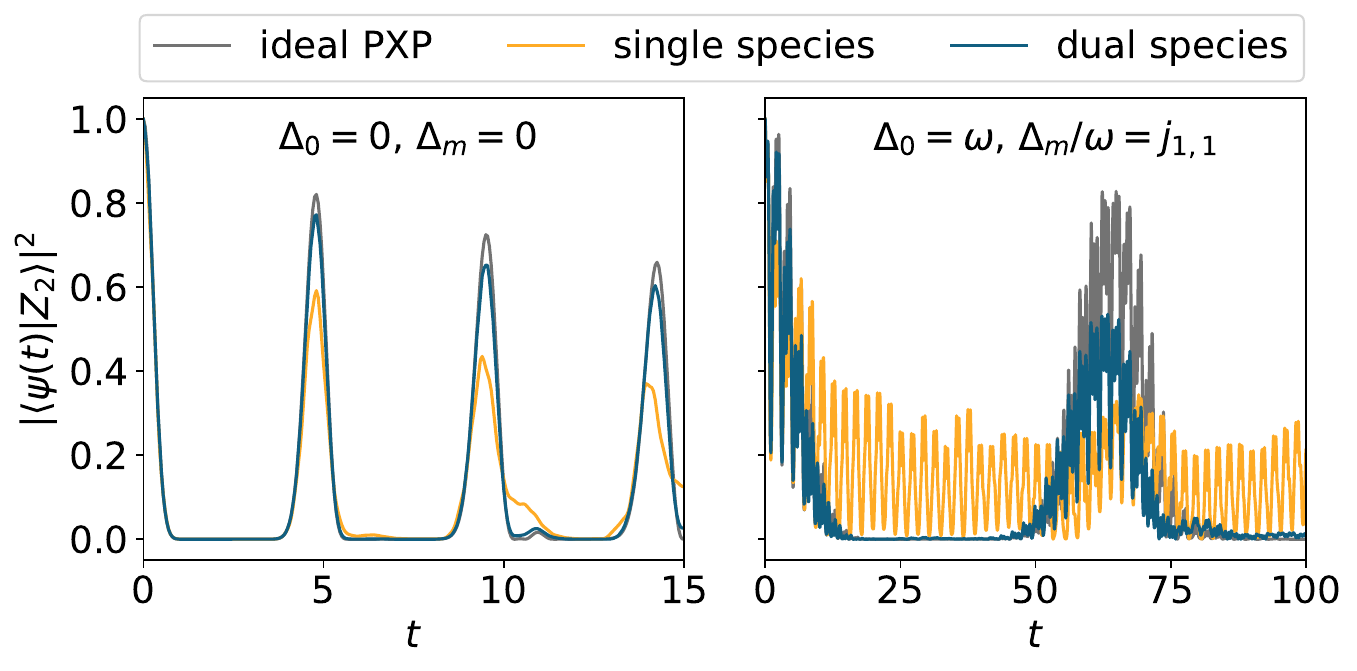}
    \caption{\textbf{Rydberg implementation.}  Return probability of the Néel ($|Z_2\rangle$) state for the ideal PXP model (grey), a single-species array with $V_1=10$ (orange), and a dual-species array with interspecies (nearest-neighbor) interaction $V_1 = 20$ and intraspecies (next-nearest-neighbor) interaction $V_2 = 0.05$ (blue). Left: static PXP model, $\Delta(t)=0$. Right: driven model at $\Delta_0=\omega=3$ and $\Delta_m/\omega = j_{1,1}$, the first zero of $J_1$. Results are obtained from an exact simulation of $H_{\rm Ryd}(t)$ on a ring of $N=14$ atoms.}
    \label{fig:dualspecies}
\end{figure}

At the first zero of $J_1$ and $\omega=3$ ($\omega/\Omega=1.5$, with $\Omega=2$), the effective kinetic term is reduced to $|g_2|/\omega^2\approx0.12$ (\cref{tab:g2}). On the other hand, neither imperfection is suppressed by the drive: the van der Waals tail commutes with $\mathcal N$ and the virtual processes conserve $\mathcal N$, so the rotating-frame phase does not dress them. At the optimal static working point, each correction is about $1/8$ of the Rabi coupling~\cite{bluvstein2021controlling}, i.e., comparable to the effective dynamics. Increasing $\omega$ reduces $|g_2|/\omega^2$ further and makes the blockade harder to maintain, since $\Delta(t)$ reaches values of order $5\omega$. At $\omega=3$ and with $d^{-6}$ interactions, we find no lattice spacing for which a single-species array reproduces the driven PXP dynamics (e.g., $V_1=10$ in~\cref{fig:dualspecies}). The $O_2$ scars therefore require a platform in which $V_2\ll |g_2|/\omega^2$ while the blockade remains strong.

Dual-species arrays provide such a platform~\cite{anand2024dual}. With the two species alternating along the chain, $V_1$ is an interspecies and $V_2$ an intraspecies interaction. The two can be tuned independently through the choice of Rydberg states, which lifts the constraint $V_2=V_1/64$. Simulating $H_{\text{Ryd}}(t)$ exactly on an $N=14$ ring with $V_1=20$ and $V_2=0.05$, we observe the main signature of the Bessel-zero scars: slow, nearly complete Néel/anti-Néel oscillations (\cref{fig:dualspecies}). This regime has not yet been demonstrated, but is within the scope of ongoing experimental efforts.

\end{document}